\documentclass[sigconf,nonacm]{acmart}

\usepackage{microtype}
\usepackage{booktabs}
\usepackage{multirow}
\usepackage{pifont}
\usepackage{enumitem}
\newcommand{\cmark}{\ding{51}}
\newcommand{\xmark}{\ding{55}}

\newcommand{\sys}{Sillage}

\newcommand{\x}{$\times$}

\setcopyright{none}
\renewcommand\footnotetextcopyrightpermission[1]{}

\begin{document}

\pagestyle{plain}

\title{\sys{}: Fast Serving of Block-Diffusion Mixture-of-Experts Language Models}

\author{Sungyoon Kim}
\affiliation{
  \institution{Samsung SDS}
  \city{Seoul}
  \country{South Korea}
}
\author{Ki-Hwan Kim}
\affiliation{
  \institution{Samsung SDS}
  \city{Seoul}
  \country{South Korea}
}
\author{Youngjun Kim}
\affiliation{
  \institution{Samsung SDS}
  \city{Seoul}
  \country{South Korea}
}
\author{Jin Yoo}
\affiliation{
  \institution{Samsung SDS}
  \city{Seoul}
  \country{South Korea}
}
\author{Hyojung Lee}
\affiliation{
  \institution{Samsung SDS}
  \city{Seoul}
  \country{South Korea}
}
\author{Kihyo Moon}
\affiliation{
  \institution{Samsung SDS}
  \city{Seoul}
  \country{South Korea}
}

\begin{abstract}
Diffusion large language models (dLLMs) have recently emerged as an alternative to autoregressive models, predicting multiple masked tokens at once and refining them over several denoising steps.
Models such as LLaDA~2.0 and 2.1 apply this to one block of tokens at a time and combine it with Mixture-of-Experts (MoE) backbones.
Although larger batches generally improve serving throughput by raising GPU utilization, increasing the batch size from 32 to 512 yields only a 1.7\x{} throughput gain for LLaDA~2.0-mini on SGLang.
This is mainly due to four costs that every denoising step repeats: host-side batch rebuilding, full-vocabulary logit gathering in the lm-head, recomputation of committed tokens whose KV no longer changes, and a tensor-parallel all-reduce after every attention and MoE layer.

We present \sys{}, a serving framework for diffusion MoE models that consists of two parts.
A \emph{freeze-aware asynchronous block-decoding engine} keeps the whole denoising step, including the commit decision, on the device in one CUDA-graph, so that the host never rebuilds the batch.
In the same graph, the lm-head returns far less information per token than full-vocabulary logits, and committed tokens whose KV has settled leave the forward pass.
An \emph{expert-parallel megakernel}, one persistent kernel per MoE layer that fuses dispatch, expert computation, and combine, removes the MoE all-reduce.
It also recovers the time that standard expert parallelism loses to uneven expert load, by filling the waits on each GPU with the shared expert and letting lightly loaded GPUs borrow experts from the busiest one.
In offline inference on 8\x{}H100, \sys{} is \textbf{2.8--4.2}\x{} faster than SGLang on the 16B LLaDA models and \textbf{1.9--2.5}\x{} on the 100B models.
Furthermore, in online serving under Poisson arrivals it sustains \textbf{2.2--7.8}\x{} the saturated request rate of SGLang.
\end{abstract}



\maketitle

\section{Introduction}
\label{sec:intro}

Diffusion large language models (dLLMs) have recently emerged as an alternative to autoregressive (AR) models~\cite{nie2025llada,ye2025dream}.
Rather than producing one token per forward pass, a dLLM predicts multiple masked tokens at once and refines them over several denoising steps.
Block diffusion models apply this to one block of tokens at a time~\cite{arriola2025block,wu2025fastdllm}.
A token is committed once the model is confident about it, and decoding advances to the next block when the whole current block is committed.
The approach has advanced quickly, and recent open model families such as LLaDA~2.0 and 2.1~\cite{llada2team2025llada2,llada21team2026llada21} combine block diffusion with mixture-of-experts (MoE) backbones.
Serving these models presents different challenges from those of serving AR models~\cite{characterization2026,dllmserve2025}.
Since every denoising step processes the whole active block of every request, a forward pass over a batch of a few hundred requests handles thousands of tokens.
With an MoE backbone, those tokens are also routed to hundreds of experts spread over several GPUs~\cite{inclusionai2025llada20card,deepseekai2024v3}.

\begin{table}[t]
\caption{Time per forward pass of SGLang at batch~32 and 512 and its growth on 8\x{}H100, GSM8K, for LLaDA~2.0-mini (diffusion) and Ling-mini-2.0 (AR). Engine time is the host idle time plus the lm-head time (GEMM, logits all-gather, and sampling), communication time is the tensor-parallel all-reduce, and model computation is the rest.}
\label{tab:cost}
\centering
\footnotesize
\setlength{\tabcolsep}{3pt}
\begin{tabular*}{\columnwidth}{@{\extracolsep{\fill}}l rrr rrr@{}}
\toprule
 & \multicolumn{3}{c}{LLaDA~2.0-mini} & \multicolumn{3}{c}{Ling-mini-2.0} \\
\cmidrule(lr){2-4}\cmidrule(lr){5-7}
ms per forward & b32 & b512 & growth & b32 & b512 & growth \\
\midrule
engine              &  7.9 & 34.9 & 4.4\x{} & 2.7 &  8.1 & 3.0\x{} \\
communication       &  1.2 &  6.8 & 5.9\x{} & 1.1 &  1.9 & 1.7\x{} \\
model computation   &  4.1 & 14.1 & 3.4\x{} & 2.4 &  3.8 & 1.6\x{} \\
\cmidrule(lr){2-4}\cmidrule(lr){5-7}
forward time (sum)  & 13.2 & 55.8 & 4.2\x{} & 6.2 & 13.9 & 2.2\x{} \\
\midrule
tokens per forward & 615 & 5019 & 8.2\x{} & 38.5 & 368 & 9.6\x{} \\
\bottomrule
\end{tabular*}
\end{table}

One would expect throughput to grow with the batch until the GPUs saturate.
In practice, however, it grows little on SGLang~\cite{zheng2024sglang,lmsys2025sglangdllm}, the stack that serves LLaDA today.
Over a batch that grows 16\x{} from 32 to 512, the run time of SGLang on a fixed set of LLaDA~2.0-mini requests falls only 1.7\x{}.
Table~\ref{tab:cost} breaks its time down for LLaDA~2.0-mini and for Ling-mini-2.0~\cite{lingteam2025ling2,inclusionai2025lingmini2card}, the AR model from which it is derived~\cite{llada2team2025llada2}, on the same SGLang build as the batch grows from 32 to 512.
Although the tokens per forward pass grow about as much for both models, the forward pass time and every part of it grow more with the batch for the diffusion model than for its AR counterpart.

Four costs make up most of this extra growth (\S\ref{sec:cost}).
Three of the costs arise because SGLang runs diffusion decoding on its AR serving engine, which handles one token per request per step~\cite{yu2022orca,zheng2024sglang}.
Built for that case, the engine rebuilds the batch on the host at every step, and its lm-head gathers full-vocabulary logits for every token to run a full softmax over them.
The dLLM path on top of it also feeds the whole block through every step, so tokens whose KV no longer changes are recomputed step after step~\cite{epoch2026,focus2026,surelock2026}.
The fourth cost comes from the tensor-parallel (TP) MoE kernels that SGLang uses, since TP adds an all-reduce after every attention and MoE layer.

In this paper we present \sys{}, a serving framework for diffusion MoE LLMs that addresses these costs in both the engine and the kernel.
Two observations shape its design.

The first is that the host batch rebuild and the recomputation of committed tokens both arise from one problem, that the set of active tokens changes at every step.
Blocks finish after different numbers of steps, so a request either waits for the slowest request in the batch or moves on to its next block independently.
Once a request moves on by itself, the batch needs to change and the host has to rebuild it.
Dropping committed tokens also runs into the same problem, since the token count and kernel shapes would change at every step~\cite{zhu2026prism}.
\sys{} therefore moves the whole denoising step, including the commit decision, onto the device and runs it as one CUDA-graph replay~\cite{nvidia2025cudagraphs} with every request advancing at its own pace.
With the step on the device, the host no longer stands in the loop.
The same replay drops committed tokens from the forward pass once their KV has settled.
Dropping them no longer changes the kernel shapes, because the engine packs the active tokens and replays one of a few captured graphs (\S\ref{sec:engine}).

The second is that a block-diffusion step suits expert parallelism (EP). EP removes the MoE all-reduce of TP, and a fused EP kernel pays off only once a step carries enough tokens~\cite{aimuyo2025flashdmoe}, which a block-diffusion step, handling a whole block per request, reaches at a smaller batch size than an AR step does.
\sys{} therefore runs each MoE layer as a single persistent EP megakernel across the GPUs of the node (\S\ref{sec:kernel}).
EP, however, wastes time of its own, since routing loads the GPUs unevenly and the busiest one bounds each layer.
To recover the time lost to this imbalance, the megakernel fills the waits on each GPU with the shared expert and lets lightly loaded GPUs borrow experts from the busiest one.

This paper makes the following contributions.
\begin{enumerate}[leftmargin=*]
\item A \textbf{freeze-aware asynchronous block-decoding engine} (\S\ref{sec:engine}) that keeps the entire denoising step on the device and supports both offline inference and online serving.
The batch is never rebuilt on the host, and the lm-head gathers three numbers per token instead of full-vocabulary logits.
Committed tokens whose KV has settled leave the forward pass, except in offline inference of the LLaDA~2.1 editing models (\S\ref{sec:freeze}).

\item An \textbf{EP megakernel} (\S\ref{sec:kernel}) for block-diffusion serving, built on an in-kernel task scheduler.
It fuses dispatch, expert GEMMs, and combine across 4--8 GPUs, overlaps the shared expert with the routed experts, and absorbs a skewed expert load through expert borrowing.
Unlike fused EP kernels for AR MoE layers, it runs inside the engine's CUDA-graph step and takes the token count of each step from the engine at replay time.

\item An \textbf{evaluation} (\S\ref{sec:eval}) across four LLaDA models and five benchmarks against three public baselines.
In offline inference \sys{} is 1.9--4.2\x{} faster than SGLang (\S\ref{sec:headline}) with accuracy within 4.1 points, and in online serving it sustains 2.2--7.8\x{} the saturated request rate of SGLang (\S\ref{sec:online}).
The engine alone, with standard fused MoE kernels, is already 2.1--3.4\x{} faster than SGLang on GSM8K.
Above a crossover of 4k--16k tokens per step, the standard fused MoE path takes up to 17\% more time than the megakernel, and below the crossover, it takes 3--9\% less at the batch sizes of Table~\ref{tab:headline}.
\end{enumerate}
\section{Background and Motivation}
\label{sec:background}

\subsection{Block-diffusion decoding and MoE}
LLaDA~2.0 and 2.1 generate text from left to right in blocks of 32 tokens by default~\cite{llada2team2025llada2}.
A block consists of a fixed number of \emph{positions}, and a position holds either a masked or a committed token.
Initially, each block is fully masked.
At each denoising step, the model runs one forward pass over the active block of every request in the \emph{batch}, the set of requests decoded together, attending to the KV cache of the prompt and the completed blocks~\cite{arriola2025block,wu2025fastdllm,ma2025dinfer}.
Masked positions whose predicted-token confidence exceeds a commit threshold $\tau$ are \emph{committed}~\cite{wu2025fastdllm,llada2team2025llada2}.
Decoding continues until all positions in the block are committed, so the number of steps varies across blocks.
A block whose positions are all committed is \emph{completed}, and only when the active block is completed does the next one become active.

LLaDA~2.1 allows committed tokens to be revised during denoising through token-to-token editing~\cite{llada21team2026llada21}.
An edited token therefore changes its KV again after its commit.
LLaDA~2.1 provides two decoding presets.
The Speed preset uses $\tau=0.5$ and an editing threshold of $0$, so a committed token is replaced whenever the predicted argmax changes.
The Quality preset uses $\tau=0.7$ and an editing threshold of $0.5$~\cite{inclusionai2026llada21card}.

The MoE layers are sparsely gated~\cite{shazeer2017outrageously,fedus2022switch} and follow the DeepSeek-V3-style layout~\cite{deepseekai2024v3}, with 256 routed experts, grouped top-8 routing, and one shared expert applied to every token~\cite{inclusionai2025llada20card}.
Every token therefore passes through eight routed experts and the shared expert.
Each family comes in two sizes: mini, with 16B total and about 1.4B active parameters, and flash, with 100B total and about 6B active~\cite{llada2team2025llada2,inclusionai2025llada20card}.
We call each of the six resulting configurations a \emph{profile}, namely 2.0-mini, 2.0-flash, and 2.1-mini and 2.1-flash in each of the two presets.

\subsection{Cost of a denoising step}
\label{sec:cost}
On the same SGLang build and scheduler setting, the forward pass of the AR model carries 9.6\x{} as many tokens at batch~512 as at batch~32 but takes only 2.2\x{} as long.
This implies that the stack itself absorbs a larger batch well.
The diffusion model gets a similar increase in tokens per forward pass, 8.2\x{}, but its forward time grows 4.2\x{}, and each of its three parts grows more than the corresponding part of the AR model (Table~\ref{tab:cost}).
In the diffusion step the engine time and the all-reduce increase 4.4\x{} and 5.9\x{}, which is far more than in the AR step.
Since the two parts make up 69 and 75\% of the forward pass at batch~32 and 512, they are the major contributors to the growth of the forward time.

The engine time comes from running a denoising step on a serving engine built for AR decoding, which rebuilds the batch on the host at every step and gathers full-vocabulary logits for every token.
Furthermore, the dLLM path on top of this engine feeds the whole block through every step and therefore recomputes tokens whose KV no longer changes, which adds to the model computation.
The all-reduce comes from TP, which sums partial outputs after every attention and MoE layer.
The rest of this section takes these four costs in turn.

\noindent\textbf{Host batch rebuild.} The GPU is idle for 5.9, 9.0, and 20.1\,ms per forward pass at batch~32, 128, and 512, which is 45, 41, and 36\% of the step respectively.
Most of this idle time, 95 and 98\% at batch~32 and 512,  goes to the scheduler, which rebuilds the batch at every step.
For every request it allocates KV cache space, inserts its tokens into the prefix cache, and builds the attention metadata.
On the other hand, the AR forward pass idles the GPU for 2.6, 4.5, and 7.3\,ms at the same batch sizes, which implies that the diffusion path leaves the GPU idle 2.0--2.7\x{} as long per forward pass.
The host loop dominates at batch~1 as well, where a characterization study of LLaDA-8B with a D2F adapter~\cite{wang2025d2f} on one H200 attributes 76\% of a single request's wall time to the CPU-side per-block loop~\cite{characterization2026}.

\noindent\textbf{Full-vocabulary lm-head and sampling.} At the end of every forward pass the lm-head projects each active token onto the vocabulary.
SGLang shards this projection over the TP ranks, but its sampler, originally built for AR decoding, needs the full distribution to sample a token and to report log-probabilities.
So it gathers every token's full logit vector across the ranks and runs a softmax over all 157k entries before the commit decision.
Diffusion decoding, however, needs only the most likely token's index and its probability to make the commit decision, so almost all of the gathered and normalized values are discarded (\S\ref{sec:lmhead}).
At batch~32 the lm-head GEMM, the all-gather of the logits, and the sampling post-processing together take 1.9\,ms per forward pass, 15\% of the forward pass, and at batch~512 they take 14.8\,ms, 26\%.

\noindent\textbf{Recomputation of committed tokens.} A committed position's KV settles within two steps, and after that, if its right neighbor is also committed, we call the position \emph{frozen}~\cite{zhu2026prism} (\S\ref{sec:freeze}).
On LLaDA~2.0-mini frozen tokens are 8\% of the tokens of a step at batch~32 and 17--25\% at batch~128 and above, yet existing stacks recompute them every step~\cite{epoch2026,focus2026,surelock2026}.
Dropping them is not free, since the token count, and therefore the kernel shapes, would change every step~\cite{zhu2026prism}.

\noindent\textbf{TP all-reduce.} TP slices every expert and every attention projection across the GPUs and sums the partial outputs after every attention and MoE layer.
The time of these all-reduces grows from 1.2 to 6.8\,ms per forward between batch~32 and 512, 5.9\x{} against 1.7\x{} for the AR model, whose all-reduces reach only 1.9\,ms at batch~512.
With EP, on the other hand, each GPU holds a subset of the routed experts in full.
A token's hidden state is sent to the GPUs that host its selected experts, and the expert outputs are combined back on the source GPU.
This replaces the MoE all-reduce of TP with dispatch and combine, two operations that move only the hidden states of the routed tokens, while the attention layers keep their all-reduce and all-gather.
Whether EP pays off depends on how many tokens a step carries, and AR serving already shows where the balance tips.
DeepSeek-V3 is served with EP so that each expert processes a large batch~\cite{deepseekai2024v3,deepseek2025infra}.
Moebius~\cite{moebius2026} also finds that EP overtakes TP at large batch in AR MoE serving.
On Qwen3-235B the crossover lies between batch~128 and 256, partially due to the per-layer all-reduce of TP.
EP, however, leaves idle time of its own, since under static expert placement the busiest rank bounds the time of each layer~\cite{megaflux2026}.
In the most skewed MoE layer of LLaDA~2.0 and 2.1 that rank carries 2.2--3.0\x{} the average expert load on 8 GPUs.
\S\ref{sec:kernel} adopts EP for the MoE layers and fills this idle time with expert borrowing (\S\ref{sec:kernel-borrow}), and \S\ref{sec:ablation} measures where EP overtakes the TP path in practice.

\subsection{Existing stacks and the gap}
The LLaDA releases serve their models with two public frameworks: SGLang's dLLM path~\cite{zheng2024sglang} and dInfer~\cite{ma2025dinfer}, the official LLaDA~2.0 framework.
Table~\ref{tab:gap} compares the two with \sys{}.
LLaDA~2.1 integrates the Alpha-MoE FP8 MoE kernels~\cite{alephalpha2025alphamoe} into SGLang for inference~\cite{llada21team2026llada21}.
These kernels run inside SGLang's step under TP, so all four costs of \S\ref{sec:cost} remain.
Beyond these public stacks, Prism~\cite{zhu2026prism}, a research runtime for one GPU without a public release, also serves LLaDA~2.0-mini and fixes the token count by rounding it up to (batch, length) buckets.
\sys{} instead packs the surviving tokens and replays one of a few captured graphs across several GPUs.
At the engine level, Epoch~\cite{epoch2026}, FlowBlock~\cite{flowblock2026}, FOCUS~\cite{focus2026}, and SureLock~\cite{surelock2026} also change the set of tokens that a denoising step computes for a request (\S\ref{sec:related}).
At the kernel level, FlashMoE~\cite{aimuyo2025flashdmoe} and UniEP~\cite{uniep2026} fuse dispatch, GEMM, and combine of an AR MoE layer into one persistent kernel.
A diffusion step adds to that layer a token count that changes from step to step (\S\ref{sec:freeze}), which the kernel of \S\ref{sec:kernel} reads from the engine at every replay.
To our knowledge, no public stack runs diffusion decoding over an MoE model with a persistent EP kernel inside one CUDA-graph step.

\begin{table}[t]
\caption{Capabilities of each stack for block-diffusion MoE serving. \cmark{} = present, \xmark{} = absent.}
\label{tab:gap}
\centering
\footnotesize
\begin{tabular}{lccc}
\toprule
 & dInfer & SGLang & \sys{} \\
\midrule
Block-diffusion decoding & \cmark & \cmark & \cmark \\
MoE backbone & \cmark & \cmark & \cmark \\
LLaDA~2.1 editing presets & \xmark & \cmark & \cmark \\
Continuous batching & \xmark & \cmark & \cmark \\
Online serving & \xmark & \cmark & \cmark \\
Device step loop & \xmark & \xmark & \cmark \\
Frozen tokens dropped & \xmark & \xmark & \cmark \\
EP megakernel & \xmark & \xmark & \cmark \\
\bottomrule
\end{tabular}
\end{table}
\section{System Overview}
\label{sec:overview}

\begin{figure*}[tp]
\centering
\includegraphics[width=0.92\textwidth]{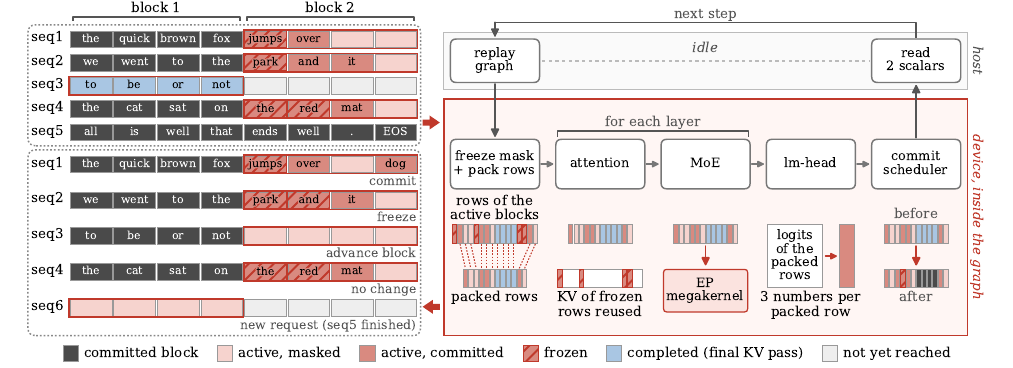}
\caption{One denoising step of the engine. Left, five slots before (top) and after (bottom) the step. Right, the step inside one CUDA-graph replay, where four of the sixteen rows of the active blocks are frozen and leave the forward pass.}
\Description{Schematic of one denoising step of the engine. Left, five request slots before and after the step. Right, the CUDA-graph replay with attention layers, MoE megakernels, lm-head and the device-side commit scheduler.}
\label{fig:engine}
\end{figure*}

\begin{figure*}[tp]
\centering
\includegraphics[width=0.92\textwidth]{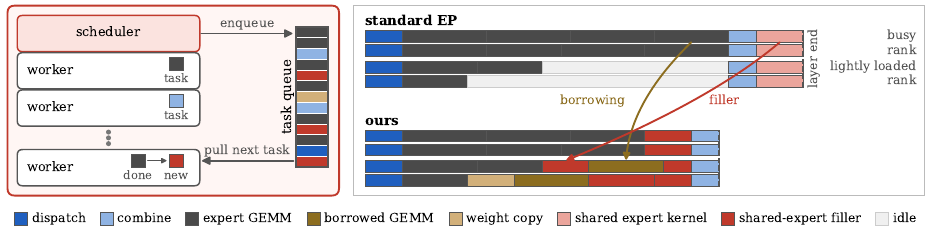}
\caption{The EP megakernel of one MoE layer. Left, the scheduler thread block and the task queue that the worker thread blocks pull from. Right, SM timelines of one layer on a busy and a lightly loaded rank, standard EP above and \sys{} below.}
\Description{Schematic of the EP megakernel for one MoE layer. Left, the scheduler thread block, the sequenced task queue and worker thread blocks on one GPU. Right, SM timelines of a busy rank and a lightly loaded rank with and without filler and borrowing.}
\label{fig:kernel}
\end{figure*}

Figures~\ref{fig:engine} and \ref{fig:kernel} show the two parts of \sys{}.
The engine owns the diffusion state and holds it in \emph{slots}, fixed entries of device tensors that each hold the decoding state of one request in the batch and take a new request once that request finishes, whether the new request comes from an offline request set or arrives online (\S\ref{sec:online}).
For each slot the engine keeps a block cursor that marks the active block, the commit age (steps since commit) of each position in that block, and the KV cache.
The engine runs one denoising step as a single CUDA-graph replay over the active blocks of all slots, and we call each token of an active block a \emph{row}, as it forms one row of the activation matrices.
The replay contains the attention layers, the MoE megakernel, the lm-head on the active rows, and a device-side commit scheduler that decides the next step's commit state and block cursors.
Of the kernels in the replay, the attention and norm kernels are reused from vLLM~\cite{kwon2023vllm}.

The megakernel is a CUTLASS/CuTe kernel~\cite{nvidia2025cutlass} launched once per MoE layer inside the graph.
It executes dispatch, gate/up GEMM with SwiGLU, down GEMM, and combine as tasks of a sequenced task queue on every GPU.
From device tensors written by the engine the kernel reads how many rows survive freezing and which experts each rank has borrowed (\S\ref{sec:freeze}, \S\ref{sec:kernel-borrow}).
Two further mechanisms inside the kernel add tasks of their own: expert borrowing, which lets a lightly loaded rank take over part of the busiest rank's expert work, and the shared-expert filler, which runs the shared expert's forward pass while a rank waits for routed rows (\S\ref{sec:kernel}).
Both pay off only when a rank has enough idle time to fill (\S\ref{sec:ablation}), so a row-count switch enables them only if the number of rows per rank lies within a range set for each profile and GPU count.
\section{Freeze-Aware Asynchronous Block-Decoding Engine}
\label{sec:engine}
The engine of \sys{} keeps the whole denoising step on the device.
The slots, their block cursors, the freeze mask of \S\ref{sec:freeze}, and the commit decision are all maintained as device tensors.
One step can therefore run as a single CUDA-graph replay, and this removes two of the three engine-level costs of \S\ref{sec:cost}: the host never rebuilds the batch (\S\ref{sec:steploop}) and frozen rows leave the forward pass (\S\ref{sec:freeze}).
In addition, the lm-head removes the third by gathering three numbers per row instead of the vocabulary (\S\ref{sec:lmhead}).

\subsection{Per-request block cursors on continuous batching}
\label{sec:cursors}
The engine holds $B$ slots, each with its own block cursor, a token buffer for the prompt and the generated blocks, and KV cache space for the whole request.
A finished slot is refilled immediately with a new request, as in continuous batching~\cite{yu2022orca}.
Slots sit at different blocks and steps, so no request waits at a boundary for the slowest one.
A step is one forward pass over whichever rows are active across the slots, and we refer to the step as \emph{asynchronous} in this sense. 

Two further mechanisms matter for online serving.
\emph{Prompt-block KV reuse.} Without reuse, an engine rewrites the KV cache of the prompt and of all committed blocks as decoding proceeds.
\sys{} keeps that KV in place and writes only the new block's KV.
This matters most for the time to the first block (\S\ref{sec:online}).
\emph{Conditional admission prefill.} Prefilling a newly admitted request inside the shared step forces every slot to wait for the longest prompt, while a separate prefill forward pass stalls every active slot for its duration.
The engine therefore prefills in a separate forward while few slots are active.
Near saturation, it folds the prefill into the shared step, unless the prompt is long enough for a separate prefill to pay off (\S\ref{sec:online}).

\subsection{Device-side step loop}
\label{sec:steploop}
The commit decision is made at the end of the graph by the commit scheduler kernel in Figure~\ref{fig:engine}.
It applies the threshold or preset rule per slot, marks the slots that finish, writes the next step's commit state and attention layout, and advances the block cursors.
The cursor of a completed block advances only after one more forward pass over all its positions has written their final KV.

After the commit decision the graph counts the rows to be active in the next step.
It counts every row that is not frozen at this step and all rows of the slots whose cursor moved or whose KV is being rewritten, so rows that freeze in the next step are still counted. 
Because the number of active rows changes from step to step, the engine captures up to eight graphs, one for each multiple of $s=\max(256,R/8)$ rows ($R$ is the full row count, $B$ times the block length), and replays the smallest one that holds the count.
The remaining rows of that graph are filled with frozen rows.
The host receives one device-to-host copy of two scalars per step, the row count that selects the graph to replay and the number of finished slots.
Slot states and output tokens are copied only on steps where a slot finishes, and no confidence ever crosses to the host.

\subsection{Row-level freezing and compaction}
\label{sec:freeze}
A position is frozen (\S\ref{sec:cost}) when it is already committed, its commit is at least two steps old (age rule), and its right neighbor is also committed (neighbor rule).
A frozen position keeps its KV and is excluded from the next step, and masked positions are never frozen.
The age rule comes from dKV-Cache~\cite{ma2025dkv}, which uses a one-step delay, and the neighbor rule from FOCUS~\cite{focus2026}.
We add the second step based on a KV probe on LLaDA~2.0-mini, where the relative change of a committed token's K is 0.15--0.42 at the first step after commit but only 0.04--0.08 at the second step.

At the start of each replay, the graph computes the freeze mask from the commit state and the ages. It then packs the surviving rows contiguously with an argsort that keeps their order, so the forward kernels receive only the active rows, padded with frozen rows to the graph size of \S\ref{sec:steploop}.
We call this exclusion and packing \emph{row compaction}.

Under compaction, however, the KV of a frozen row stays at the value of its last forward pass.
The editing models keep changing committed tokens of the block, and since a frozen row's KV is not refreshed, each block needs more steps to commit (10--20\% more steps at batch~64 on 4 GPUs).
For the LLaDA~2.1 editing presets, compaction is therefore off in offline inference, so every row stays in the forward pass and the kernel receives the full batch.
Online serving, on the other hand, keeps compaction on because at light load most slots do not hold active request, so compaction removes most rows of a step and this saving outweighs the stale KV.
There an edit does not reset a position's age, so an edited position can freeze with the KV computed for its previous token.

\subsection{Sharded lm-head statistics}
\label{sec:lmhead}
Across the ranks, the engine gathers three numbers per row instead of the full logit vector, and the commit decision still uses the exact probability.
The commit rule needs only the most likely token and its probability.
With the vocabulary sharded over the ranks, SGLang gathers every row's full logit vector and runs the softmax on it (\S\ref{sec:cost}).
For $T$ active rows and a vocabulary of $V$=157k this gather moves $T\times V$ values.
dLLM-Serve~\cite{dllmserve2025} bounds the peak size of this tensor by splitting the rows into chunks, but still materializes the full vocabulary for every row.
The engine instead runs the lm-head on the active rows only and gathers no full logit vector.
Each rank $r$ reduces its shard of the logits to three numbers per row: the shard's maximum logit, the vocabulary index of that maximum, and the shard's log-sum-exp $\mathrm{lse}_r$.
The third number is needed because the probability is normalized over the whole vocabulary, not over one shard.
The global maximum is the largest shard maximum, with its index taken from the shard that holds it, and the global log-sum-exp is $\mathrm{lse}=\log\sum_r \exp(\mathrm{lse}_r)$.
The probability $\exp(\max-\mathrm{lse})$ is therefore mathematically identical to the full-softmax value, and only the floating-point summation order differs.
\section{EP Megakernel for Block-Diffusion Serving}
\label{sec:kernel}
\sys{} runs each MoE layer under EP as a single megakernel and uses the kernel to fill the idle time that EP leaves.
We choose EP because it replaces the MoE all-reduce of TP (\S\ref{sec:cost}), and we fuse the layer into one persistent kernel because block diffusion supplies many rows per step, and such a kernel pays off once a step carries enough of them~\cite{aimuyo2025flashdmoe} (\S\ref{sec:ablation}).
However, under EP, the busiest rank bounds each layer while the thread blocks of the other ranks idle (Figure~\ref{fig:kernel}, right).
Furthermore, the shared expert runs as a separate kernel under standard EP and adds its time serially.
To recover both losses, the kernel runs on an in-kernel task scheduler (\S\ref{sec:kernel-structure}), absorbs the skew by borrowing hot experts (\S\ref{sec:kernel-borrow}), and overlaps the shared expert with the idle time of the lightly loaded ranks (\S\ref{sec:kernel-shared}).

\subsection{Kernel structure}
\label{sec:kernel-structure}
The megakernel executes an MoE layer as a stream of small tasks inside one persistent kernel, not as a sequence of kernel launches.
The tasks are scheduled by an in-kernel task scheduler that we developed in house (Figure~\ref{fig:kernel}, left). 
The megakernel launches thread blocks, one per SM, of which one is the scheduler and the rest are workers.
The scheduler writes task descriptors into a sequenced task queue and hands them to idle workers in queue order.
Every step, the megakernel reads its inputs from device tensors written by the engine: the packed active rows of \S\ref{sec:freeze}, the number of rows on each rank, and the borrowing plan of \S\ref{sec:kernel-borrow}.
The routed MoE work on the packed active rows consists of four task types that follow the path of a row.
\begin{itemize}[leftmargin=*]
\item A dispatch task on the rank that owns an expert pulls the rows routed to that expert from the source ranks' peer-mapped buffers over NVLink into a local slab.
The slab holds the rows of each expert in a contiguous range.
\item Gate/up (with SwiGLU) and down tasks run expert GEMM tiles over the contiguous rows of one expert.
\item A combine task reduces the weighted expert outputs back into the row on its source rank.
\end{itemize}
No collective library runs inside the layer, and a task that needs rows from another rank waits on arrival counters inside its worker, so no block waits on a barrier for the whole layer.
The peer-mapped buffers come from the CUDA virtual memory management API.
At initialization each rank allocates its row buffers as shareable allocations, exchanges their handles once, and maps the buffers of every peer into its own address space, so a task on one GPU addresses the memory of another GPU directly.
Dispatch and combine tasks move rows with TMA, the first through a shared-memory ring buffer and the second as a reduce-add, and expert borrowing copies expert weights the same way.

\subsection{Absorbing the skew by borrowing experts}
\label{sec:kernel-borrow}
\sys{} lets a lightly loaded rank \emph{borrow} a hot expert under a plan that holds across steps.
Expert placement is static in standard EP, but the load is not (\S\ref{sec:cost}).
Combine tasks on a lightly loaded rank wait for the busiest rank's outputs, so many of its workers sit idle.
To even out the load, a \emph{planner} on the host reads the routing of recent steps and decides which expert a lightly loaded rank should borrow.
The planner gathers how many tokens each source rank sends to each expert.
It then moves token shares, the tokens of one source rank for one expert, from the busiest rank to the least loaded rank, largest share first.
It stops when no further move lowers the maximum load.
The receiving rank borrows a new expert only if the share reaches a token threshold and the rank is below its borrowing bound, both of which are set per profile.
The planner writes the borrowing plan into the dispatch table, a device table the megakernel reads at replay, so the new plan takes effect without recapturing the graph.
In the next forward, copy tasks are enqueued first and load the weights of newly borrowed experts into a reserved buffer on the borrower.
Tasks of a borrowed expert wait until its copy completes, while the GEMMs of the other experts run alongside the copy.

MegaFlux~\cite{megaflux2026} also absorbs routing skew inside an AR megakernel by replicating hot experts at runtime, but it replans at every layer.
Replanning costs host time, and each newly borrowed expert must be copied.
The busiest rank of a layer changes in only 3--13\% of consecutive steps, so a plan made from recent loads stays valid across many steps.
The planner replans every 64 steps, because replanning every 32 steps took 16\% of the step time on the host.
A replan also does not start from scratch.
It keeps every borrowed expert that still receives tokens, as long as the borrower stays within its bound, and moves shares only to fix the imbalance that remains.
A borrowed expert therefore usually stays on the rank that already holds its weights, so each time the planner replans, only a few experts need a new copy.
Borrowing pays off only when a rank has enough idle time to fill, so the row-count switch of \S\ref{sec:overview} enables it only inside a per-profile range of rows per rank, and \S\ref{sec:ablation} measures its gain.

\subsection{Overlapping the shared expert}
\label{sec:kernel-shared}
The shared expert is applied to every token and does not depend on the arrival of routed rows.
To use this independent work while routed tasks wait for remote rows, \sys{} enqueues the shared-expert GEMM in the megakernel as \emph{filler} tasks after the routed tasks.
Workers that have no routed tasks left execute these tasks, reducing idle time on lightly loaded ranks.

As with borrowing, the benefit depends on the amount of work per rank.
At small row counts, there is little idle time to fill, so adding such extra tasks can cost more than they save.
The switch of \S\ref{sec:overview} therefore enables filler tasks at launch only within a row-count range set for each profile and GPU count.
\section{Evaluation}
\label{sec:eval}

\subsection{Setup}
\label{sec:setup}
\noindent\textbf{Hardware.} One node with 8\x{}H100 80GB (NVLink).

\noindent\textbf{Models.} LLaDA~2.0-mini, 2.0-flash, LLaDA~2.1-mini, and 2.1-flash, all with blocks of 32 tokens.
The LLaDA~2.1 models run in their Speed and Quality presets, which gives the six profiles of \S\ref{sec:background}.

\noindent\textbf{Benchmarks.} The main benchmark is GSM8K~\cite{cobbe2021gsm8k} at a generation length of 512 tokens.
We run its train and test questions together as one set of 8792 requests with the same prompt format, and GSM8K means this set unless a table or figure states otherwise.
Accuracy is scored on all 8792 requests of the offline set in the same run.
The serving workload of \S\ref{sec:online} uses GSM8K questions with few-shot examples that bring each prompt to about 1k tokens, and we call it few-shot GSM8K.
Online serving also uses prompts from ShareGPT~\cite{sharegpt2023}.
The original HumanEval~\cite{chen2021humaneval} and MBPP~\cite{austin2021mbpp} sets have only 164 and 257 problems, so two runs of the same setting differ in wall time by up to 30\% and 26\%.
We therefore extend them to 1312 and 1285 requests by few-shot prompting (63--99\% of the prompts exceed 512 tokens), and MATH500~\cite{hendrycks2021math,lightman2024verify} to 1200 requests with generation length 1024 tokens.

\noindent\textbf{Baselines.} dInfer with its SGLang backend~\cite{ma2025dinfer}, SGLang in bf16 with TP~\cite{zheng2024sglang,lmsys2025sglangdllm}, and SGLang with the Alpha-MoE FP8 MoE kernels~\cite{alephalpha2025alphamoe} that LLaDA~2.1 integrates~\cite{llada21team2026llada21}.
SGLang runs its default diffusion implementation, under which each scheduler iteration runs one denoising forward pass over at most $B$ running requests, and keeps its default chunked-prefill size of 8192 tokens.
Every stack runs one copy of the model over all GPUs of a run with tensor or expert parallelism, the setting that the 100B flash models need because one copy of them does not fit in one GPU.
Each baseline is run at its best such setting for each model and batch size, and on the mini models Table~\ref{tab:headline} also gives its own best batch.
Alpha-MoE supports only the flash models at TP=8 and the mini models at TP=4, and dInfer supports LLaDA~2.0 only.

\noindent\textbf{Metrics.} Offline inference reports the \emph{steady wall}, the wall time of the whole run excluding graph capture and warm-up, at a stated batch size $B$. 
For the baselines the same quantity is the client-measured wall time of the run after a separate warm-up, so neither side counts capture or warm-up.
Kernel traces such as those behind Table~\ref{tab:cost} cover every forward pass, prefill included, in the \emph{steady window} of a run, after the batch first fills and before it starts to drain.
The frozen-row shares of \S\ref{sec:cost}, in turn, are whole-run values whose denominator counts the rows of empty slots during the drain, so they understate the share among occupied slots.
Serving mode reports throughput and end-to-end latency (E2E) at p50 and p99 against the arrival rate.
As the arrival rate rises, the throughput of a server first follows it and then levels off at a ceiling, and we call that ceiling the \emph{saturated request rate}.
Table~\ref{tab:serving} reports the saturated request rate as the highest throughput over the arrival rates we run.
The time to the first block runs from the arrival of a request to the commit of its first block.
Accuracy is exact match (GSM8K, MATH500) or pass@1 (HumanEval, MBPP) with the same scorer for all stacks, one scorer process at a time.
Parity is tested with McNemar's test on the 8792 paired GSM8K requests~\cite{mcnemar1947}.

\noindent\textbf{Runs.} The GSM8K entries of Table~\ref{tab:headline} outside brackets are the median of three runs for \sys{}, SGLang and Alpha-MoE, whose wall times differ by 0.3--1.2\% for \sys{} and 0.3--2.5\% for the baselines.
The bracketed entries and the last three columns of the table are single runs, as is every GSM8K value outside the table unless its caption says otherwise.
Each baseline run is preceded by a warm-up on a different dataset, so that its prefix cache does not hold the measured prompts.

\noindent\textbf{Use of AI tools.} The research idea, the problem definition, and the experiment design are the authors' own.
The authors used Claude Code to search for related literature, and they read and verified every cited paper against its source.
They also used it to draft the engine code and the evaluation scripts, to launch the experiment runs, and to aggregate their logs and results.
They reviewed all generated code and verified its correctness with unit tests and by reproducing the results.

\subsection{Main result}
\label{sec:headline}

\begin{table*}[t]
\caption{Results on 8\x{}H100 for GSM8K and, in the last three columns, the speed-up over SGLang bf16 on HumanEval, MBPP, and MATH500 with the accuracy difference in points in parentheses. Brackets give the baseline's own best batch when it differs. OOM = out of memory, n/a = model not supported.}
\label{tab:headline}
\centering
\footnotesize
\setlength{\tabcolsep}{4pt}
\begin{tabular}{llrrrrrrrrrrr}
\toprule
Model & $B$ & \multicolumn{2}{c}{\sys{}} & \multicolumn{2}{c}{SGLang bf16} & \multicolumn{2}{c}{Alpha-MoE FP8} & dInfer & Speed-up & \multicolumn{3}{c}{Speed-up vs bf16 (acc diff, pts)} \\
 & & time (s) & acc & time (s) & acc & time (s) & acc & time (s) & vs bf16 (vs FP8) & HumanEval & MBPP & MATH500 \\
\midrule
2.0-mini & 512 & 70.56 & 0.942 & 282.01 & 0.938 & n/a & & OOM & 4.00\x{} & 2.84 (+0.2) & 3.90 (-2.0) & 3.70 (+1.2) \\
2.1-mini Speed & 256 & 53.64 & 0.912 & 174.57 [165.33 @512] & 0.924 & n/a & & n/a & 3.25\x{} [3.08\x{}] & 3.83 (-1.9) & 3.37 (-3.2) & 4.19 (-2.6) \\
2.1-mini Quality & 256 & 65.44 & 0.927 & 198.87 [187.57 @512] & 0.926 & n/a & & n/a & 3.04\x{} [2.87\x{}] & 3.74 (+1.7) & 2.84 (0.0) & 3.81 (-0.4) \\
2.0-flash & 128 & 299.65 & 0.942 & 628.70 & 0.941 & 543.37 & 0.942 & OOM & 2.10\x{} (1.81\x{}) & 2.24 (-0.4) & 2.51 (+0.4) & 2.53 (+1.2) \\
2.1-flash Speed & 128 & 196.47 & 0.925 & 380.73 & 0.927 & 327.40 & 0.926 & n/a & 1.94\x{} (1.67\x{}) & 2.11 (-4.1) & 1.90 (-0.9) & 2.32 (-1.4) \\
2.1-flash Quality & 128 & 215.22 & 0.932 & 433.04 & 0.934 & 372.70 & 0.931 & n/a & 2.01\x{} (1.73\x{}) & 2.36 (-0.2) & 2.05 (-1.2) & 2.36 (+1.2) \\
\bottomrule
\end{tabular}
\end{table*}

\sys{} is the fastest stack on every profile by a wide margin. Table~\ref{tab:headline} compares the stacks at the batch size where \sys{} runs best.
Every baseline runs at the same batch size, and on the 2.1-mini presets SGLang's own best batch, 512, is given in brackets as well.
On the 16B mini models \sys{} is 3.0--4.0\x{} faster than SGLang.
The LLaDA~2.1 editing presets gain almost as much as LLaDA~2.0 although row compaction is off on them (\S\ref{sec:freeze}), and \S\ref{sec:ablation} traces their gain to the rest of the engine.
On the 100B flash models \sys{}, which runs bf16 weights, is 1.9--2.1\x{} faster than SGLang bf16 and 1.7--1.8\x{} faster than the Alpha-MoE FP8 MoE kernels.
Against the baselines' own best batch of 256 the flash speed-ups are 1.6--1.8\x{} over SGLang and 1.4--1.5\x{} over Alpha-MoE (single runs, \S\ref{sec:scaling}).
The flash gains are smaller than the mini gains even at the same batch, 3.2\x{} on 2.0-mini against 2.1\x{} on 2.0-flash at batch~128 (Figure~\ref{fig:scaling}).
dInfer runs out of memory at these batch sizes of Table~\ref{tab:headline}, and at the largest batch it completes, it is still 2.0--2.7\x{} slower than \sys{} (Figure~\ref{fig:scaling}).

The last three columns of Table~\ref{tab:headline} give the speed-ups over SGLang on HumanEval, MBPP, and MATH500 at the best batch of \sys{} for each profile and benchmark.
On mini, \sys{} is 2.8--4.2\x{} faster than SGLang at the same batch, and against SGLang's own best batch of 512 the speed-ups are 2.2--3.2\x{} (single runs).
On flash, \sys{} is 1.9--2.5\x{} faster than SGLang at the same batch, but SGLang was measured on these benchmarks only up to batch~128, where it still gets faster with the batch.

The accuracy of \sys{} differs from that of SGLang by at most a few points on the runs of Table~\ref{tab:headline}.
On GSM8K \sys{} and SGLang agree within 0.5 percentage points on five profiles, and on 2.1-mini Speed SGLang is 1.2 points higher.
On HumanEval, MBPP, and MATH500 the gap stays within 4.1 points, and SGLang is higher on every benchmark of 2.1-mini Speed and 2.1-flash Speed.
\S\ref{sec:parity} tests these gaps with a paired test.

\subsection{Batch scaling}
\label{sec:scaling}

\begin{figure}[t]
\centering
\includegraphics[width=\columnwidth]{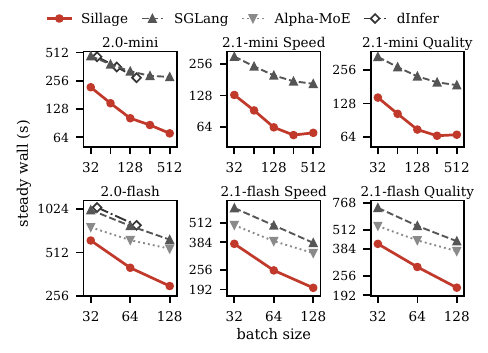}
\caption{Steady wall against batch size on 8\x{}H100, GSM8K, six profiles. Points at the batch of Table~\ref{tab:headline} are three-run medians, and other points are single runs.}
\Description{Line chart of steady wall time against batch size on a logarithmic axis for six profiles and four stacks on GSM8K with 8 H100 GPUs.}
\label{fig:scaling}
\end{figure}

The lead of \sys{} holds along the whole batch axis and does not depend on picking one batch size.
Figure~\ref{fig:scaling} plots the steady wall of every stack from batch~32 to 512 on the mini models and to 128 on the flash models, and shows that the curve of \sys{} lies below the baselines at every point.
Up to the batch of Table~\ref{tab:headline}, every stack gets faster as the batch grows, and on every profile the speed-up of \sys{} over SGLang and Alpha-MoE is larger at that batch than at batch~32.
On LLaDA~2.0-mini, for example, the speed-up over SGLang grows from 2.2\x{} at batch~32 to 4.0\x{} at batch~512, as the run time of \sys{} falls 3.1\x{} over this range against 1.7\x{} for SGLang.
This is because the engine time of SGLang keeps its share of the forward time (Table~\ref{tab:cost}) while \sys{} has neither the host batch rebuild nor the full-vocabulary lm-head.

On LLaDA~2.0-mini row compaction also removes a growing share of the rows on top of that, so the gap widens most there.
On the 2.1-mini presets the curve of \sys{} turns up slightly between 256 and 512.
Row compaction is off there, so a larger batch adds no frozen rows to skip, and every forward pass carries the full row count.
The drain, the tail of the run after the last admission, therefore runs at the full per-step cost, and at batch~512 it is still 17--23\% of the run.
For this reason Table~\ref{tab:headline} runs these presets at 256 while SGLang is given its own best, 512.
The flash profiles run fastest at batch~128, so Table~\ref{tab:headline} and Figure~\ref{fig:scaling} use that batch.
\sys{} completes batch~256 on all three flash profiles but runs slower than at 128, whereas SGLang and Alpha-MoE still gain there (single runs).

The gain holds on 4 GPUs as well. 
At the best batch of each mini profile, \sys{} is 2.5--3.0\x{} faster than SGLang and 2.3--2.9\x{} faster than Alpha-MoE at TP=4 (Table~\ref{tab:scaling4}, single runs).

\begin{table}[t]
\caption{GSM8K wall time (s) on 4\x{}H100 at the best batch of each mini profile (in parentheses), single runs.}
\label{tab:scaling4}
\centering
\footnotesize
\begin{tabular}{lrrr}
\toprule
Profile & \sys{} & SGLang & Alpha-MoE \\
\midrule
2.0-mini (512) & 96.1 & 292.3 & 274.9 \\
2.1-mini Speed (128) & 76.8 & 208.4 & 193.3 \\
2.1-mini Quality (128) & 94.1 & 237.2 & 220.5 \\
\bottomrule
\end{tabular}
\end{table}

\subsection{Online serving}
\label{sec:online}

\begin{figure*}[tp]
\centering
\includegraphics[width=\textwidth]{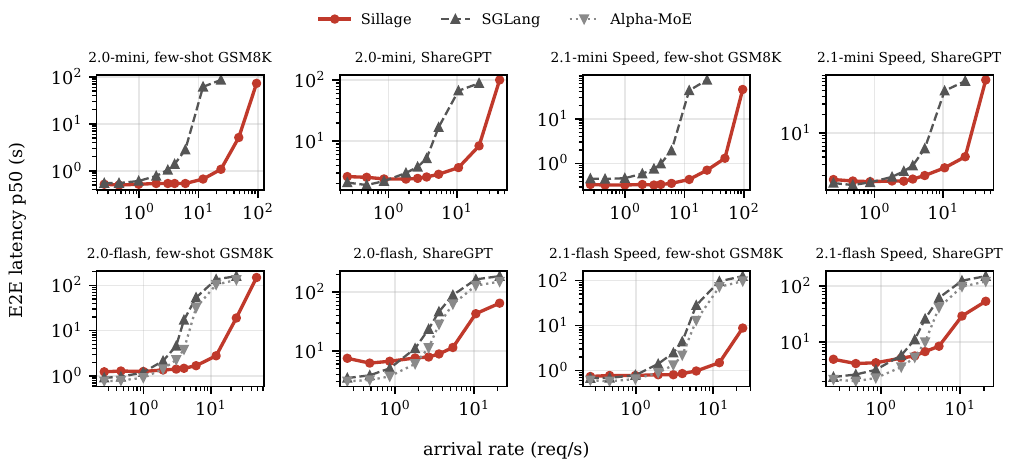}
\caption{E2E latency p50 against the arrival rate on 8\x{}H100 with 64 slots under Poisson arrivals, for few-shot GSM8K (1k-token prompts, about 150--220 generated tokens) and ShareGPT (about 500 generated tokens).}
\Description{Line charts of end-to-end latency p50 on a logarithmic scale against arrival rate for four profiles and two workloads, comparing the proposed system with SGLang and Alpha-MoE.}
\label{fig:serving}
\end{figure*}

\begin{table}[t]
\caption{Saturated request rate (req/s) on 8\x{}H100 with 64 slots under Poisson arrivals.}
\label{tab:serving}
\centering
\footnotesize
\begin{tabular}{lrrr}
\toprule
Workload & \sys{} & SGLang & Alpha-MoE \\
\midrule
2.0-mini few-shot GSM8K & 45.30 & 6.19 & n/a \\
2.0-mini ShareGPT & 17.58 & 4.82 & n/a \\
2.1-mini Speed few-shot GSM8K & 56.25 & 7.25 & n/a \\
2.1-mini Speed ShareGPT & 20.86 & 5.54 & n/a \\
2.0-flash few-shot GSM8K & 15.23 & 3.65 & 4.41 \\
2.0-flash ShareGPT & 5.81 & 2.55 & 3.07 \\
2.1-flash Speed few-shot GSM8K & $\geq$18.21 & 4.60 & 5.53 \\
2.1-flash Speed ShareGPT & 6.80 & 3.10 & 3.72 \\
\bottomrule
\end{tabular}
\end{table}

In online serving \sys{} sustains several times the saturated request rate of the baselines.
Figure~\ref{fig:serving} plots E2E latency against the arrival rate on few-shot GSM8K and ShareGPT~\cite{sharegpt2023}, from light load to saturation, and Table~\ref{tab:serving} gives the saturated request rate of each stack.

At light load \sys{} runs few active rows per step, so every task of the megakernel runs at its fixed cost (\S\ref{sec:limitations}).
The baselines therefore match or beat \sys{} on every workload except few-shot GSM8K on the mini models, until the curves cross below 4\,req/s as enough slots become busy to fill the tasks of the megakernel (Figure~\ref{fig:serving}).
The baselines rebuild a growing batch on the host at every step, while \sys{} keeps the step on the device and reuses the prompt KV (\S\ref{sec:cursors}).
As a result, every baseline saturates within the nine arrival rates of the sweep, whereas \sys{} reaches its ceiling on most workloads only in further runs at 42--96\,req/s.
The saturated request rate of \sys{} is 1.8--7.8\x{} that of the fastest baseline of each workload (Table~\ref{tab:serving}).
Specifically, \sys{} sustains 3.6--7.8\x{} the saturated request rate of SGLang on the mini models, and on the flash models 2.2--4.2\x{} that of SGLang and 1.8--3.5\x{} that of Alpha-MoE.

Two of the serving mechanisms of \S\ref{sec:cursors} account for part of this lead.
With the rest of the engine fixed, prompt-block KV reuse raises the saturated request rate of 2.0-mini by 23\% and halves the light-load time to the first block, and conditional admission prefill cuts that time by a further 2.7--3.1\x{}.

\subsection{Ablation}
\label{sec:ablation}

\begin{table*}[t]
\caption{Ablation on 8\x{}H100, GSM8K. Change in wall time when one mechanism is turned off, relative to full \sys{} (positive = the mechanism helps). Entries are medians of three runs, except the full \sys{} wall times of the mini profiles at batch~128 and of the 2.1-mini presets at batch~512, which are single runs. The engine-only variant keeps the whole engine and replaces the megakernel by standard fused MoE plus collectives. n/a = mechanism off by policy.}
\label{tab:ablation}
\centering
\footnotesize
\setlength{\tabcolsep}{3.2pt}
\begin{tabular}{lrrrrrrrrrrrr}
\toprule
 & \multicolumn{2}{c}{2.0-mini} & \multicolumn{2}{c}{2.1-mini Speed} & \multicolumn{2}{c}{2.1-mini Quality} & \multicolumn{2}{c}{2.0-flash} & \multicolumn{2}{c}{2.1-flash Speed} & \multicolumn{2}{c}{2.1-flash Quality} \\
Variant & 128 & 512 & 128 & 512 & 128 & 512 & 64 & 128 & 64 & 128 & 64 & 128 \\
\midrule
Full \sys{} wall time (s) & 102.29 & 70.56 & 63.56 & 56.31 & 74.44 & 66.89 & 401.00 & 299.65 & 253.92 & 196.47 & 293.87 & 215.22 \\
no shared-expert filler & +6.0 & +8.8 & +4.9 & n/a & +5.0 & n/a & +4.8 & +9.4 & +3.7 & +9.3 & +6.5 & +10.7 \\
no expert borrowing & n/a & +11.9 & +4.1 & +11.6 & n/a & +11.4 & +5.0 & +8.1 & +4.9 & +11.0 & n/a & +11.3 \\
no freeze-aware path & +9.4 & +23.9 & n/a & n/a & n/a & n/a & +6.0 & +7.4 & n/a & n/a & n/a & n/a \\
engine only & $-10.2$ & +16.6 & $-2.1$ & +12.3 & $-8.4$ & +3.5 & $-16.8$ & $-9.4$ & $-15.9$ & $-6.4$ & $-20.0$ & $-6.9$ \\
\bottomrule
\end{tabular}
\end{table*}

\begin{figure}[t]
\centering
\includegraphics[width=\columnwidth]{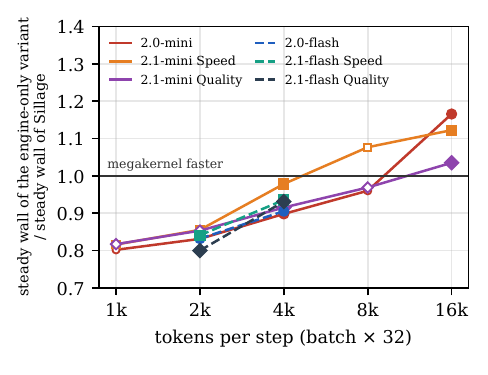}
\caption{Wall time of the engine-only variant over that of full \sys{} against tokens per step (batch \x{} 32), GSM8K, 8\x{}H100, six profiles. Filled markers are the entries of Table~\ref{tab:ablation}, and hollow markers are single runs from the batch sweep.}
\Description{Line chart of the wall-time ratio of the engine-only variant to the full system against tokens per step for six profiles, with a horizontal line at one.}
\label{fig:ratio}
\end{figure}

The engine is the largest source of the gain, and the megakernel adds to it once a step carries enough rows. Table~\ref{tab:ablation} turns one mechanism off at a time on all six profiles at two batch sizes, and Figure~\ref{fig:ratio} follows the megakernel along the batch axis.

\begin{figure}[t]
\centering
\includegraphics[width=\columnwidth]{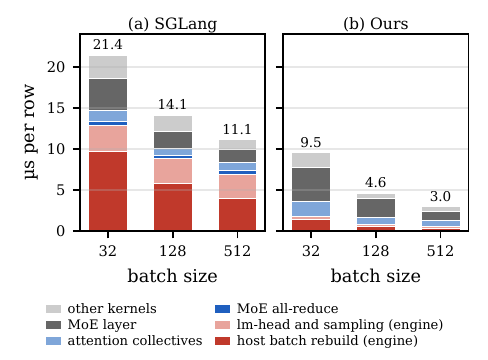}
\caption{Forward time per row on LLaDA~2.0-mini for SGLang (left) and \sys{} (right) at batch 32, 128, and 512, from an Nsight Systems profile of one GPU in the steady window (8\x{}H100, GSM8K).}
\Description{Grouped bar chart of forward time per row for SGLang and the proposed system at three batch sizes, split into host batch rebuild, lm-head and sampling, MoE all-reduce, attention collectives, the MoE layer (the MoE kernels of SGLang or the megakernel), and other kernels (attention, GEMM, norm, and copies).}
\label{fig:rows}
\end{figure}

\noindent\textbf{Costs of a denoising step.} Decomposed like SGLang's forward pass (Table~\ref{tab:cost}), the forward pass of \sys{} spends a small fraction of SGLang's time per row on host idle time and on the lm-head, and the MoE all-reduce is removed (Figure~\ref{fig:rows}).
As a result, GPU~0 runs a kernel during 86 and 89\% of the steady window at batch~32 and 512, against 56 and 62\% under SGLang.
Furthermore, its tensor cores are active 2.8--3.9\x{} as often as under SGLang.
\sys{} also carries more rows per forward pass than SGLang at the same batch.
Every slot contributes its active rows to every step, and no slot waits for the others to finish a block.
SGLang instead batches prefill-stage and decode-stage requests in different iterations and caps a prefill chunk at 8192 tokens.

\noindent\textbf{Freeze-aware path.}
On LLaDA~2.0, turning the freeze-aware path off lengthens the run by 6--24\%, and on 2.0-mini the path is the largest single term.
Its value grows with the batch, and so does the share of frozen rows, from 8\% at batch~32 to 25\% at batch~512.
On the 2.1 presets, row compaction is off in offline batches (\S\ref{sec:freeze}), so the freeze-aware path drops no rows and Table~\ref{tab:ablation} marks it n/a.

\noindent\textbf{Per-request block cursors.} Replacing them by synchronous groups, which advance a block only when every member has finished it, makes 2.0-mini 2.9\x{} and 2.1\x{} slower at batch~128 and 512.
The freeze-aware path is off in both variants, and the loss comes from each group waiting for its slowest request at every block.

\noindent\textbf{The in-kernel mechanisms.} The shared-expert filler and expert borrowing are each worth about a tenth of the wall time at the larger batch wherever they are on.
At the smaller batch each is worth about half of that.
Both fill time that only a skewed, well-filled step leaves idle, so their value grows with the rows per rank.

\noindent\textbf{Megakernel crossover.} To isolate the megakernel we keep the engine identical and swap only the MoE layer for the standard fused MoE path, a fused MoE kernel followed by the TP all-reduce, which is the engine-only variant of Table~\ref{tab:ablation}.
Which of the two is faster depends on the tokens per step.
At 2k--4k tokens per step the standard path is faster on every profile, and at 16k the megakernel is faster on all three mini profiles.
Figure~\ref{fig:ratio} traces this with the ratio of the two wall times, which rises with tokens per step on every profile, steepest on 2.0-mini.
The crossover lies between 4k and 8k on 2.1-mini Speed and between 8k and 16k on 2.0-mini and 2.1-mini Quality.
The flash profiles stay below the crossover up to batch~128, and the engine-only variant runs out of memory at batch~256 on 2.0-flash.
It also runs out of memory on the HumanEval and MBPP sets at batch~512 on the mini profiles, where \sys{} completes.

\noindent\textbf{Attribution to the megakernel.} Filler and borrowing have no counterpart in the standard fused MoE path.
Both are tasks of the same persistent kernel as dispatch, the routed GEMMs, and combine, so their gain is attributed to the megakernel.
Outside the MoE layer the two variants run the same kernels, so the difference between them comes from the MoE layer and its communication alone.

\noindent\textbf{Editing models.} On the LLaDA~2.1 presets row compaction is off (\S\ref{sec:freeze}).
On 2.1-mini the megakernel is slower than the standard fused MoE path at batch~128 and faster at 512, and on 2.1-flash it is slower at both batch sizes (Table~\ref{tab:ablation}), so it contributes only at the larger batch of 2.1-mini.
The gain of these presets over SGLang therefore comes from the rest of the engine, that is, the per-request cursors, the device-side step loop, and the lm-head statistics.
Even so, the speed-ups are nearly as large as on LLaDA~2.0 (Table~\ref{tab:headline}), so the engine without row compaction accounts for most of a gain of this size.

\subsection{Accuracy parity}
\label{sec:parity}

\begin{table}[t]
\caption{McNemar's test on the 8792 paired GSM8K requests of the first run of each profile in Table~\ref{tab:headline}. Requests answered correctly only by \sys{} / only by the baseline, and the two-sided $p$. n/a = model not supported.}
\label{tab:mcnemar}
\centering
\footnotesize
\setlength{\tabcolsep}{3pt}
\resizebox{\columnwidth}{!}{%
\begin{tabular}{lrrrrrr}
\toprule
 & \multicolumn{3}{c}{vs SGLang bf16} & \multicolumn{3}{c}{vs Alpha-MoE FP8} \\
Profile & \sys{} & SGLang & $p$ & \sys{} & Alpha-MoE & $p$ \\
\midrule
2.0-mini (512) & 143 & 105 & 0.019 & n/a & & \\
2.1-mini Speed (256) & 245 & 348 & $<10^{-4}$ & n/a & & \\
2.1-mini Quality (256) & 207 & 218 & 0.63 & n/a & & \\
2.0-flash (128) & 101 & 87 & 0.34 & 91 & 85 & 0.71 \\
2.1-flash Speed (128) & 147 & 183 & 0.054 & 162 & 183 & 0.28 \\
2.1-flash Quality (128) & 138 & 129 & 0.62 & 162 & 143 & 0.30 \\
\bottomrule
\end{tabular}}
\end{table}

\sys{} changes the answers of individual requests in both directions, and on four of the six GSM8K profiles the two directions balance.
Every accuracy in this paper comes from a run whose wall time or speed-up is also reported, and Table~\ref{tab:mcnemar} tests the first run of each profile against its baseline. 

\noindent\textbf{Paired test.} Against SGLang, four profiles show no significant difference, 2.0-mini favors \sys{} significantly, and 2.1-mini Speed favors SGLang significantly.
Against Alpha-MoE no flash profile differs significantly.
The differences are small in absolute terms (Table~\ref{tab:headline}).
Three runs of \sys{} on each profile give identical accuracy, so the differences are not run-to-run noise on our side.
They come from the commit decision on the device, which does not reproduce SGLang's decisions request by request.

\noindent\textbf{The Speed-preset gap.} The Speed preset is the one case with a consistent gap.
On 2.1-mini Speed \sys{} is a few points below SGLang on HumanEval, MBPP, and MATH500 at batch~128, where the gap is significant on MBPP and MATH500 ($p<0.01$), and on 2.1-flash Speed \sys{} is below SGLang on all three at batch~128 (Table~\ref{tab:headline}).
On MBPP most of the requests that only SGLang answers correctly receive a different but complete answer from \sys{}, and on MATH500 most of them are unfinished at the generation limit.
We have not identified the cause.
The Quality presets and the LLaDA~2.0 models are within about two points in both directions.

\subsection{Fairness}
\label{sec:fairness}
All stacks run the same requests, the same scorer, and the same GPUs.
The attention and norm kernels of \sys{} are taken from vLLM~\cite{kwon2023vllm}.
Baselines run at their own best setting for each model and batch size after a warm-up on a different dataset.
On the mini models Table~\ref{tab:headline} also gives their own best batch.
Our own configuration follows one policy for all runs with row compaction on for LLaDA~2.0 and off for the 2.1 presets in offline inference (\S\ref{sec:freeze}).

Baseline failures are reported.
dInfer runs out of memory above batch~128 on mini and 64 on flash, and its block~64 batch~1 configuration collapses in accuracy, so we use block~32.
As for precision, the comparison with Alpha-MoE is bf16 (\sys{}) against FP8.
\sys{} has an FP8 per-tensor option that we do not use, so that all numbers are obtained in bf16.
Epoch~\cite{epoch2026} and Prism~\cite{zhu2026prism} also run LLaDA~2.0 models but are not public multi-GPU serving stacks.
The public implementations of FOCUS~\cite{focus2026} fail under EP or TP on both LMDeploy and SGLang, so FOCUS runs only as one model copy per GPU, outside the setting of our comparison.
We therefore discuss these three systems in \S\ref{sec:related} instead of measuring them.

On baseline maturity, SGLang's LLaDA~2.0 and 2.1 support is the path contributed by Ant Group, the organization behind dInfer~\cite{lmsys2025sglangdllm}.
Its LLaDA~2.1 support ships with the model release~\cite{llada21team2026llada21,inclusionai2026llada21card}, and Alpha-MoE replaces its MoE kernel.
SGLang's dLLM path and Alpha-MoE both run diffusion decoding on the same AR serving engine, and to our knowledge they are the fastest public stacks for these models.

A separate question is whether the gain rests on the megakernel rather than on the engine.
It does not, since the same engine with the standard fused MoE path is still 2.1--3.4\x{} faster than SGLang on the six profiles of Table~\ref{tab:headline}.
The factor is 2.1--2.3\x{} on flash and 3.0--3.4\x{} on mini, single runs on the 2.1-mini presets.
\section{Discussion and Limitations}
\label{sec:limitations}
\noindent\textbf{Small batch.} At batch~1 with short prompts, \sys{} is 1.1--2.0\x{} slower than SGLang and 1.9--2.6\x{} slower than dInfer.
A single block (32 tokens by default) spread over 256 experts leaves every tile padded and every task at its fixed cost, and the freeze-aware engine has almost nothing to skip.
A deployment with mostly single, short requests should therefore use the standard fused MoE path, which the engine also supports (\S\ref{sec:ablation}).

\noindent\textbf{Megakernel below its crossover.} The megakernel overtakes the standard fused MoE path only above a crossover of 4k--16k tokens per step (\S\ref{sec:ablation}).
At the batch sizes of Table~\ref{tab:headline}, four of the six profiles sit below the crossover, the three flash profiles at 4k tokens per step and 2.1-mini Quality at 8k.
There the standard fused MoE path takes 3--9\% less time than the megakernel, while on 2.0-mini and 2.1-mini Speed it takes 17\% and 8\% more (Table~\ref{tab:ablation} and Figure~\ref{fig:ratio}).

\noindent\textbf{Light-load serving.} At 0.25\,req/s the baselines are equal or faster on every workload except few-shot GSM8K on the mini models.
On flash ShareGPT, the light-load E2E of \sys{} is 2.1--2.5\x{} that of the baselines (Figure~\ref{fig:serving}).

\noindent\textbf{Scope.} All results come from a single node of H100 GPUs, with the LLaDA~2.0 and 2.1 models in bf16 and a block length of 32 tokens.
The LLaDA~2.1 editing presets run without row compaction in offline inference (\S\ref{sec:freeze}), so they do not yet benefit from it.
Accuracy in serving mode is not reported, and the cause of the Speed-preset accuracy gap (\S\ref{sec:parity}) is open.
\section{Related Work}
\label{sec:related}
\noindent\textbf{MoE megakernels and communication fusion.} FlashMoE~\cite{aimuyo2025flashdmoe} and UniEP~\cite{uniep2026} fuse a distributed MoE layer into one persistent kernel.
Comet~\cite{zhang2025comet}, FLUX~\cite{chang2024flux}, and TileLink~\cite{zheng2025tilelink} overlap computation with communication at tile granularity.
DeepEP~\cite{zhao2025deepep} provides fast all-to-all for EP.
MPK~\cite{wu2025mpk} compiles an entire model into one persistent kernel, and the Hazy Research megakernel~\cite{spector2025megakernel} hand-builds one for Llama-1B on a single GPU.
Perseus, RaMP, and ParallelKittens~\cite{perseus2026,ramp2026,parallelkittens2025} extend persistent and EP execution.
MegaFlux~\cite{megaflux2026} absorbs expert-load skew inside a megakernel by replicating hot experts under a plan it redraws at every layer.
All of them target AR models in training or decoding.
\sys{} adopts the persistent EP structure and adds the shared-expert filler and expert borrowing, whose plan lasts across denoising steps.

\noindent\textbf{dLLM inference.} Fast-dLLM~\cite{wu2025fastdllm} introduces KV caching and parallel decoding for dLLMs, and dInfer~\cite{ma2025dinfer}, the official LLaDA~2.0 framework, integrates such algorithms with system optimizations.
dKV-Cache~\cite{ma2025dkv} caches KV of a token, one step after it is decoded.
FlowBlock~\cite{flowblock2026} refines several blocks of one request together, which it calls a wavefront, and packs the wavefronts of different requests into one forward pass.
FOCUS and SureLock~\cite{focus2026,surelock2026} reduce the active rows per request, which FOCUS uses to enlarge the effective batch.
CreditDecoding~\cite{creditdecoding2025}, multi-block editing~\cite{multiblockedit2026}, and dMoE~\cite{dmoe2026} change the commit rule or study MoE dLLMs.
Prism~\cite{zhu2026prism} rounds the row count up to buckets (\S\ref{sec:background}) and splits a step under a token budget.

Epoch~\cite{epoch2026} skips the routed experts for committed positions, caching their expert outputs and sending only the uncommitted rows through dispatch and combine, while attention and the shared expert still process every position.
\sys{} instead runs the commit decision, the freeze mask, and the row packing inside one CUDA-graph replay on multiple GPUs, so that frozen rows leave the whole forward pass.

\noindent\textbf{dLLM serving.} dLLM-Serve, BlockServe, and TeDiServe (formerly DiLaServe)~\cite{dllmserve2025,blockserve2026,dilaserve2026} schedule requests for dLLMs on top of existing kernels.
dInfer~\cite{ma2025dinfer} and SGLang's dLLM path~\cite{zheng2024sglang,lmsys2025sglangdllm} are the frameworks that the LLaDA~2 releases use for serving, and LLaDA~2.1 adopts the Alpha-MoE kernels~\cite{alephalpha2025alphamoe,llada21team2026llada21} for its inference.

\noindent\textbf{LLM serving.} Continuous batching~\cite{yu2022orca}, paged KV~\cite{kwon2023vllm}, chunked prefill~\cite{agrawal2024sarathi}, and disaggregation~\cite{zhong2024distserve} are key techniques in today's AR serving engines.
\sys{} keeps the first two and lets each request proceed through its blocks independently.
\section{Conclusion}
\label{sec:conclusion}
On existing stacks, serving diffusion MoE LLMs at large batch is mainly limited by the four costs repeated at every denoising step: the host-side batch rebuilding, the gathering of full-vocabulary logits in the lm-head, recomputation of frozen rows, and the TP all-reduce after every MoE layer.
\sys{} removes the first three in its engine by keeping the step loop and the commit decision on the device, reducing the lm-head output, and dropping frozen rows from the forward pass.
It also removes the fourth with a persistent EP megakernel by replacing the all-reduce and filling the idle time that EP leaves with the shared expert and borrowed experts.
To our knowledge, \sys{} is the first stack to run diffusion decoding over an MoE model with a persistent EP kernel inside one CUDA-graph step.
In offline inference \sys{} is 2.8--4.2\x{} faster than SGLang on the 16B mini models and 1.9--2.5\x{} on the 100B flash models, and in online serving it sustains 2.2--7.8\x{} the saturated request rate of SGLang.
Two limits remain, however.
Below 4k--16k tokens per step the standard fused MoE path is still the better choice, so at light serving load the baselines match or beat \sys{}.
The editing presets of LLaDA~2.1 also do not yet benefit from row compaction in offline inference.
Once a step carries enough rows, in offline inference and in online serving near saturation, \sys{} lets throughput grow with the batch.

\bibliography{references}
\bibliographystyle{ACM-Reference-Format}

\end{document}